\PassOptionsToPackage{hidelinks}{hyperref}
\PassOptionsToPackage{numbers,sort&compress}{natbib}

\documentclass[mlabstract]{jmlr}
\jmlrproceedings{arXiv}{Preprint}

\usepackage{longtable}
\usepackage[utf8]{inputenc}
\usepackage[T1]{fontenc}
\usepackage{amsmath,amssymb}
\usepackage{graphicx}
\usepackage{booktabs}
\usepackage{microtype}
\usepackage[margin=0.85in]{geometry}
\usepackage{booktabs}
\usepackage[load-configurations=version-1]{siunitx} 

\theorembodyfont{\upshape}
\theoremheaderfont{\scshape}
\theorempostheader{:}
\theoremsep{\newline}

\jmlrvolume{}
\firstpageno{1}

\jmlryear{2026}
\jmlrworkshop{}

\title[Geometric Signatures of Compounding Error]{
Geometric Signatures of Compounding Error \\
in Sequential Recommendation
}

\author{
  \Name{Pervez Shaik} \Email{pervez.research@gmail.com}\\
  \addr Independent Researcher
}

\begin{document}

\maketitle

\begin{abstract}
When sequential recommenders feed their predictions back into the input history, an initial ranking error can affect subsequent recommendations. We study how this error propagation changes the geometry of the model’s hidden states. By replacing items in observed user sequences with counterfactual alternatives, we compare continuations that return to the observed sequence with those generated autoregressively. Across three Amazon Reviews categories, autoregressive continuations remain separated from the clean trajectories and show lower retrieval accuracy. Their hidden-state paths exhibit lower bending energy and greater straightness, while moving farther from clean reference states. Together with increased manifold detour ratios, these findings are consistent with trajectories that cut across the model’s natural activation manifold. To measure how nearby contexts evolve, we extend Ollivier–Ricci curvature from static item neighborhoods to distributions of counterfactual rollout endpoints, using optimal transport to compare these distributions. The resulting trajectory-level curvature is negative on average in all three categories, indicating that nearby contexts tend to produce more widely separated future distributions. Higher static curvature of recent-history items is associated with less expansive dynamics in two categories, with substantial variation across domains. These results characterize the geometry of compounding error and provide a framework for studying the stability of sequential recommendation.

\end{abstract}

\section{Introduction}

Sequential recommenders predict the next item from a user's interaction history. When recommended items become part of this history, an incorrect prediction can influence subsequent recommendations. Repeated feedback can then cause errors to accumulate over time. This problem is closely related to compounding error in imitation learning~\citep{pmlr-v9-ross10a,pmlr-v15-ross11a,foster2024behavior} and exposure bias in sequence prediction~\citep{DBLP:journals/corr/RanzatoCAZ15,bengio2015scheduled}. These effects have been studied through their impact on prediction quality, but how they develop within a recommender's hidden representations remains less understood.

Aggregate performance metrics can reveal a decline in recommendation quality, but they do not explain how the model's internal state changes as errors accumulate. Does the hidden state move irregularly through representation space, or does it follow a more consistent path away from the states produced by the observed sequence? Does this path remain close to the regions occupied by clean hidden states? Understanding these changes may help identify patterns of instability that are not apparent from retrieval metrics alone.

We investigate these questions by replacing items in observed user sequences with counterfactual alternatives and tracking the resulting hidden states. We compare continuations that return to the observed sequence with those that use the model's own predictions. Across three Amazon Reviews categories, autoregressive continuations remain separated from the clean trajectories. Their paths have lower bending energy and greater straightness, indicating more directed motion (Section~\ref{sec:phenomenon}). Two additional diagnostics show that these states lie farther from clean reference states and that their direct transitions are shorter than the corresponding routes through the reference-state graph. Together, these observations are consistent with trajectories that cut across the model's natural activation manifold.

We also study whether nearby starting contexts lead to similar futures. We extend Ollivier--Ricci curvature to rollout dynamics by using optimal transport to compare distributions of hidden states reached through counterfactual continuations (Section~\ref{sec:traj}). The resulting curvature is negative on average across all three categories, indicating that differences between nearby contexts tend to be amplified during rollout. We further examine its relationship with the static curvature of recent-history items and find an association in two of the three categories (Appendix~\ref{app:static-grading}). These analyses connect the geometry of individual trajectories with the sensitivity of future states to changes in context.

\section{Related Work}
\label{sec:related}

Compounding error has been studied in imitation learning~\citep{pmlr-v9-ross10a,pmlr-v15-ross11a,foster2024behavior} and in recommendation through work on exposure bias and counterfactual data augmentation~\citep{pmlr-v139-gupta21c,10.1145/3404835.3462855,zhang2021causerec}. These studies examine how errors affect subsequent predictions and how their impact can be reduced. Our work complements this perspective by examining the trajectories of hidden states as errors propagate.

Geometric approaches provide tools for studying the structure of learned representations. Ollivier--Ricci curvature has been used to analyse graph bottlenecks~\citep{topping2021understanding} and to guide propagation in recommender graphs~\citep{xu2026neural}. In these settings, curvature describes the structure of the graph. We apply the same construction to rollout dynamics, comparing distributions of possible future states reached from nearby contexts (Section~\ref{sec:traj}).

A related line of work studies the geometry of a network's activation manifold. Wurgaft et al.~\citep{wurgaft2026manifold} show that paths following this manifold preserve natural model behaviour, whereas straight Euclidean paths can leave it. Motivated by this distinction, we use naturalness and detour-ratio diagnostics to examine whether autoregressive continuations exhibit a similar pattern as errors accumulate. Further discussion is provided in Appendix~\ref{app:related}.

\section{Setup}

We conduct experiments on three categories from Amazon Reviews 2023~\citep{hou2026bridging}: Video Games, with 64,039 users and 33,611 items; Movies \& TV, with 726,286 users and 117,180 items; and Automotive, with 489,076 users and 160,114 items. We apply 5-core filtering and retain a capped number of recent interactions for each user. Evaluation follows a leave-one-out protocol with full-item ranking~\citep{10.1145/3535335}.

We use SASRec~\citep{kang2018self}, a sequential recommendation model based on self-attention. SASRec combines item embeddings with positional information and uses causal self-attention to represent the interaction history, allowing each position to attend only to itself and preceding positions. The resulting representation is used to score candidate items for the next interaction. We track the model's hidden states as the input sequence is extended to examine how a change in the history affects subsequent representations.

To introduce a controlled change, we replace the observed item $i_t$ at position $t$ with a counterfactual item $\tilde{i}_t$. We consider plausible substitutions, selected from the model's top-ranked candidates, and random substitutions. After the replacement, we continue the sequence in two ways. In the teacher-forced setting (A), subsequent inputs are the observed items from the original sequence. In the autoregressive setting (B), subsequent inputs are the model's own predictions. We compare the hidden states $h_\tau$ in both settings with those from a clean, unperturbed sequence. This comparison allows us to examine how the effect of a substitution develops when the model receives observed inputs or continues using its own outputs. Unless otherwise stated, we report results for plausible substitutions.

We also use Ollivier--Ricci curvature to describe the local structure of the item embedding space. We construct a $k$-nearest-neighbour graph over items and compare the neighbourhoods of two items, $x$ and $y$. Curvature is defined as
\begin{equation}
\kappa(x,y) = 1 - \frac{W_1(m_x,m_y)}{d(x,y)}, \qquad
m_x = \frac{1}{|\mathcal{N}(x)|}
\sum_{z \in \mathcal{N}(x)} \delta_z,
\label{eq:orc}
\end{equation}
where $\mathcal{N}(x)$ is the set of neighbours of $x$, and $m_x$ assigns equal probability mass to each neighbour. Here, $\delta_z$ denotes a point mass at item $z$, $d(x,y)$ is the graph distance between the two items, and $W_1(m_x,m_y)$ is the Wasserstein-1 distance between their neighbourhood distributions.

The Wasserstein distance measures the minimum cost of transporting probability mass from one neighbourhood distribution to the other. Curvature compares this cost with the distance between the central items. Positive curvature indicates that their neighbourhoods are relatively close, while negative curvature indicates that the neighbourhoods are more separated, as can occur around graph bottlenecks. We estimate the transport cost using entropic regularisation~\citep{cuturi2013sinkhorn}.

\section{How Compounding Error Changes Hidden-State Trajectories}
\label{sec:phenomenon}

We first examine whether the model recovers after a counterfactual item is introduced. At each step $\tau$, we measure the Euclidean distance between the perturbed hidden state $h_\tau$ and the corresponding state from the clean sequence:
\begin{equation}
D(\tau) = \|h_\tau - h_\tau^{\text{clean}}\|_2.
\label{eq:divergence}
\end{equation}
A decrease towards zero indicates recovery towards the clean trajectory, while a nonzero plateau indicates persistent separation over the observed rollout.

\begin{figure}[t]
\centering
\includegraphics[width=\linewidth]{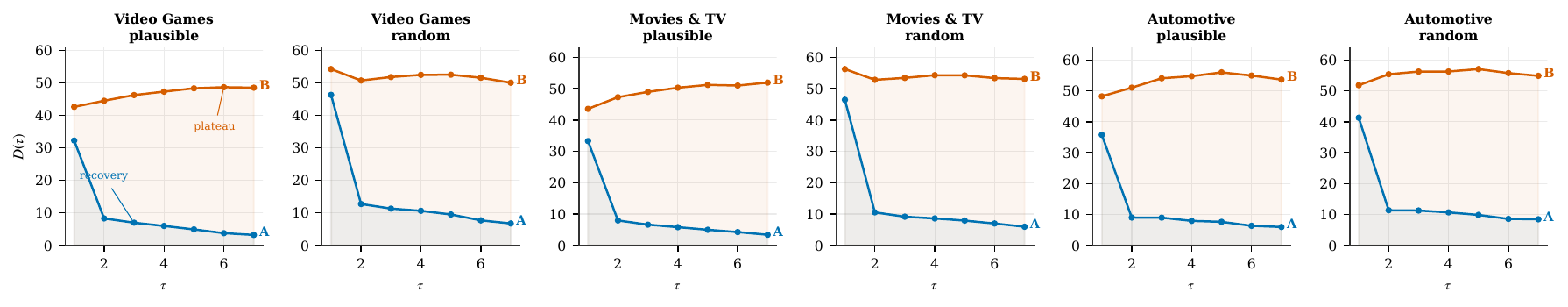}
\caption{Distance from the clean hidden-state trajectory, measured by $D(\tau)$ in Eq.~\eqref{eq:divergence}, across three domains and two substitution types. Teacher-forced continuations (A) approach the clean trajectory, while autoregressive continuations (B) remain separated over the observed rollout.}
\label{fig:divergence}
\end{figure}

Figure~\ref{fig:divergence} shows different behaviour under the two continuation settings. In the teacher-forced setting (A), the distance decreases towards zero as the model receives subsequent items from the observed sequence. In the autoregressive setting (B), the distance remains elevated and approximately levels off. Thus, continuing with the model's own predictions sustains the effect of the perturbation. This separation is accompanied by lower retrieval hit rates relative to CLEAN (Appendix~\ref{app:retrieval}).

We next examine the shape of these trajectories. Persistent separation could arise from irregular movement through representation space or from a more direct path away from the clean trajectory. To characterise this movement, we use bending energy~\citep{bookstein1989principal} and a path straightness ratio~\citep{benhamou2004tortuosity}:
\begin{equation}
E = \sum_\tau
\|h_{\tau+1} - 2h_\tau + h_{\tau-1}\|_2^2,
\qquad
\tau_{\text{path}} =
\frac{\|h_T - h_0\|_2}
{\sum_\tau \|h_{\tau+1} - h_\tau\|_2}.
\label{eq:shape}
\end{equation}
Bending energy measures changes between successive displacement vectors and therefore depends on both their direction and magnitude. Lower values indicate more consistent movement between steps. The straightness ratio compares the distance between the trajectory's endpoints with its total path length. For a nonzero path length, this ratio lies in $[0,1]$, with larger values indicating a more direct path.

The upper block of Table~\ref{tab:shape} shows that autoregressive continuations have lower bending energy and higher straightness ratios than CLEAN in every domain. Teacher-forced continuations remain close to CLEAN on both measures. These results indicate that autoregressive trajectories follow more direct paths, although the size of the difference varies across domains.

To understand where these paths lie, we compare them with the structure formed by clean hidden states. Work on activation manifolds suggests that naturally occurring hidden states can occupy a curved, lower-dimensional region of the full representation space~\citep{wurgaft2026manifold}. Following this region may require a curved path, whereas a direct Euclidean transition can pass through regions that are rarely visited by clean states. We examine whether autoregressive continuations exhibit this pattern using two complementary diagnostics.

The first diagnostic, naturalness, measures proximity to a reference pool $\mathcal{R}$ of clean hidden states:
\begin{equation}
\mathcal{N}(h;\mathcal{R}) =
\frac{1}{k}
\sum_{r \in \mathrm{NN}_k(h;\mathcal{R})}
\|h-r\|_2,
\label{eq:naturalness}
\end{equation}
where $\mathrm{NN}_k(h;\mathcal{R})$ denotes the $k$ nearest reference states to $h$. Despite its name, a larger naturalness value means that the state is farther from nearby clean examples. This provides an empirical measure of departure from the clean reference distribution.

The second diagnostic, the detour ratio, compares a direct transition with a route through the reference states. We construct a $k$-nearest-neighbour graph on $\mathcal{R}$ and use its shortest-path distance, $d_{\mathcal{R}}$, to approximate distances along the reference structure. Let $a_\tau$ be the nearest reference state to $h_\tau$. We define
\begin{equation}
\mathcal{D}(\tau) =
\frac{d_{\mathcal{R}}(a_\tau,a_{\tau+1})}
{\|h_{\tau+1}-h_\tau\|_2}.
\label{eq:detour}
\end{equation}
A ratio near one means that the graph route between the anchors and the direct transition have similar lengths. A larger ratio means that travelling through the reference graph requires a longer route, consistent with a direct transition taking a shortcut across its structure. Because the graph distance is measured between reference anchors, this ratio is an approximate diagnostic rather than an exact test of manifold membership.

\begin{figure}[t]
\centering
\includegraphics[width=0.59\linewidth]{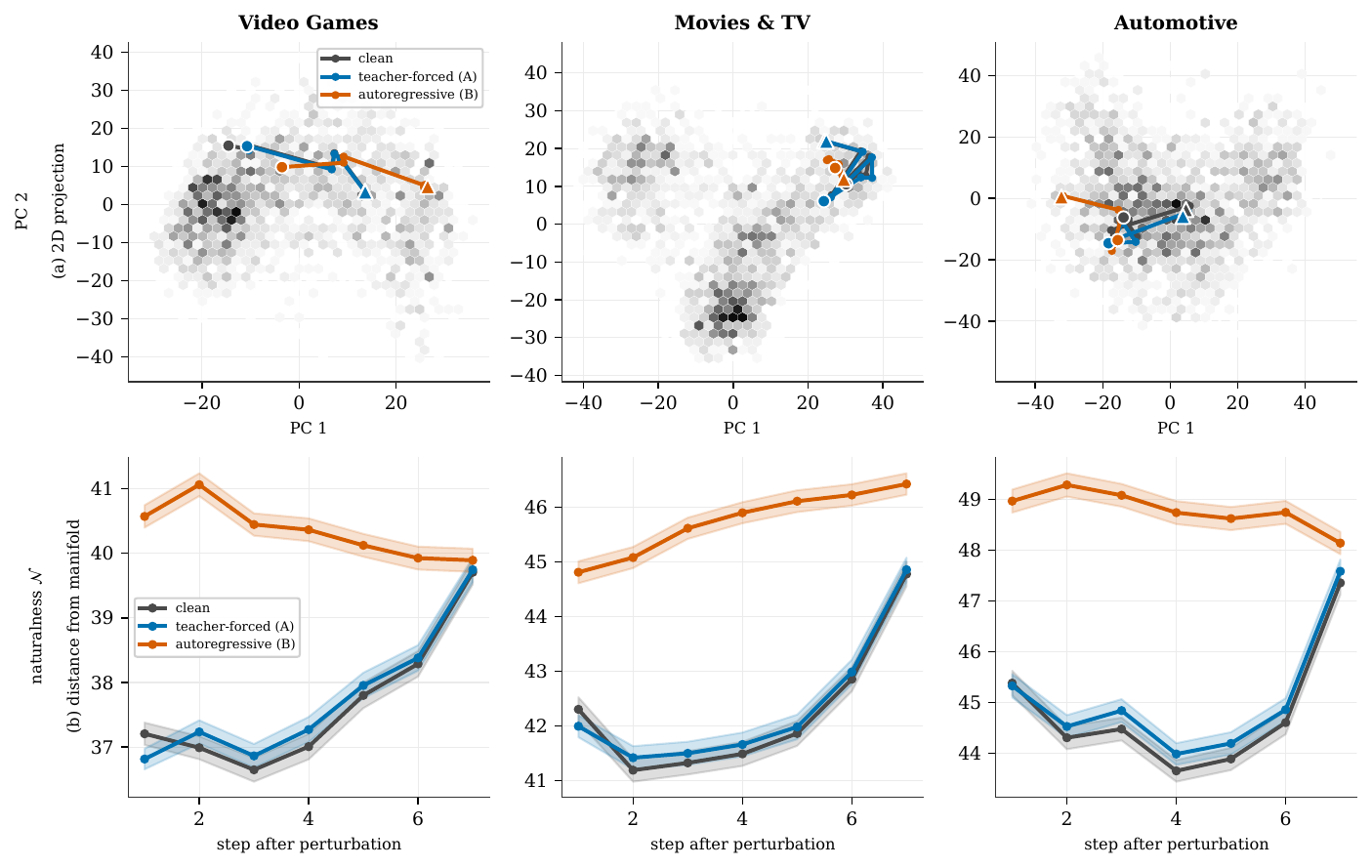}
\caption{Hidden-state trajectories relative to the clean reference pool. (a) Two-dimensional PCA projection of $\mathcal{R}$, with darker regions indicating a higher density of projected reference states. Example CLEAN, A, and B trajectories are overlaid; circles mark their starts and triangles their endpoints. (b) Mean naturalness $\mathcal{N}$ at each step, with shaded bands showing $\pm$ one standard error. Higher values indicate greater distance from nearby clean reference states.}
\label{fig:manifold}
\end{figure}

The lower block of Table~\ref{tab:shape} shows higher naturalness values for B in all three domains, indicating greater distance from clean reference states. Detour ratios are also higher under B, ranging from $1.67$ to $1.83$, compared with $0.97$ to $1.19$ for CLEAN and $1.06$ to $1.38$ for A. Figure~\ref{fig:manifold} illustrates the reference-state distribution and example trajectories, together with naturalness over successive steps. Although the temporal patterns differ across domains, B generally remains farther from clean reference states over much of the rollout.

Taken together, these measurements show that autoregressive continuations follow more direct paths while remaining less aligned with the clean reference distribution. This pattern is consistent with motion across the model's natural activation manifold. The diagnostics describe the geometry associated with error propagation; they do not establish that departure from the manifold causes the decline in retrieval performance.

\begin{table}[t]
\centering
\small
\caption{Trajectory geometry under CLEAN, teacher-forced (A), and autoregressive (B) continuations. Lower bending energy $E$ indicates smaller changes between successive displacement vectors, while higher $\tau_{\text{path}}$ indicates a more direct path. Higher $\mathcal{N}$ indicates greater distance from clean reference states. Higher $\mathcal{D}$ indicates a longer reference-graph route relative to the direct transition.}
\label{tab:shape}
\begin{tabular}{lcccccc}
\toprule
& \multicolumn{3}{c}{$E$}
& \multicolumn{3}{c}{$\tau_{\text{path}}$} \\
\cmidrule(lr){2-4}\cmidrule(lr){5-7}
Domain       & CLEAN & A     & B     & CLEAN & A     & B     \\
\midrule
Video Games  & 9.730 & 9.743 & 8.197 & 0.271 & 0.272 & 0.409 \\
Movies \& TV & 9.669 & 9.705 & 7.465 & 0.275 & 0.275 & 0.541 \\
Automotive   & 9.549 & 9.611 & 8.880 & 0.248 & 0.245 & 0.296 \\
\midrule
& \multicolumn{3}{c}{$\mathcal{N}$}
& \multicolumn{3}{c}{$\mathcal{D}$} \\
\cmidrule(lr){2-4}\cmidrule(lr){5-7}
Domain       & CLEAN & A     & B     & CLEAN & A    & B    \\
\midrule
Video Games  & 37.74 & 38.25 & 40.38 & 1.19  & 1.38 & 1.79 \\
Movies \& TV & 41.99 & 42.52 & 45.58 & 0.97  & 1.08 & 1.67 \\
Automotive   & 45.12 & 45.50 & 50.40 & 0.98  & 1.06 & 1.83 \\
\bottomrule
\end{tabular}
\end{table}

\section{Trajectory-Level Ricci Curvature}
\label{sec:traj}

The previous section examines the geometry of individual hidden-state trajectories. We now ask whether nearby starting contexts lead to similar future states, or whether their differences are amplified during rollout. To study this, we adapt the Ollivier--Ricci construction in Eq.~\eqref{eq:orc}. Instead of comparing item neighbourhoods in a graph, we compare distributions of possible future hidden states generated from two nearby contexts.

For each context $c_x$, we sample $m$ plausible counterfactual first items and continue each resulting sequence autoregressively for $L$ steps. Let $h_x^{(i)}$ denote the final hidden state of the $i$th continuation. These endpoints form an empirical distribution:
\begin{equation}
\hat{m}_x = \frac{1}{m} \sum_{i=1}^{m} \delta_{h_x^{(i)}},
\qquad
h_x^{(i)} =
\mathrm{rollout}_L\!\big(c_x,\tilde{\imath}^{(i)}\big).
\label{eq:future-measure}
\end{equation}
Here, $\delta_{h_x^{(i)}}$ assigns a point mass to the corresponding endpoint, so each sampled continuation receives equal weight. We repeat this procedure for a nearby context $c_y$ to obtain $\hat{m}_y$. The two distributions describe the future states reachable from the respective contexts under the sampled counterfactual continuations.

We use the Wasserstein-1 distance to compare these future distributions and normalise it by the Euclidean distance between the starting context representations:
\begin{equation}
\kappa_{\text{traj}}(c_x,c_y)
=
1 -
\frac{W_1(\hat{m}_x,\hat{m}_y)}
{\|c_x-c_y\|_2}.
\label{eq:traj-curv}
\end{equation}
This quantity measures whether the separation between the future distributions is smaller or larger than the initial separation between the contexts. Positive curvature indicates contraction over the rollout horizon: the future distributions are closer under the transport distance than the starting contexts are under the Euclidean distance. Negative curvature indicates expansion, with the future distributions more widely separated relative to the starting distance. A value of zero marks equal separation under these measures.

Trajectory-level curvature therefore characterises the sensitivity of future-state distributions to differences in the starting context. Contraction alone does not imply that the resulting recommendations are correct; it indicates that the two contexts lead to more similar future distributions.

\begin{figure}[t]
\centering
\includegraphics[width=0.57\linewidth]{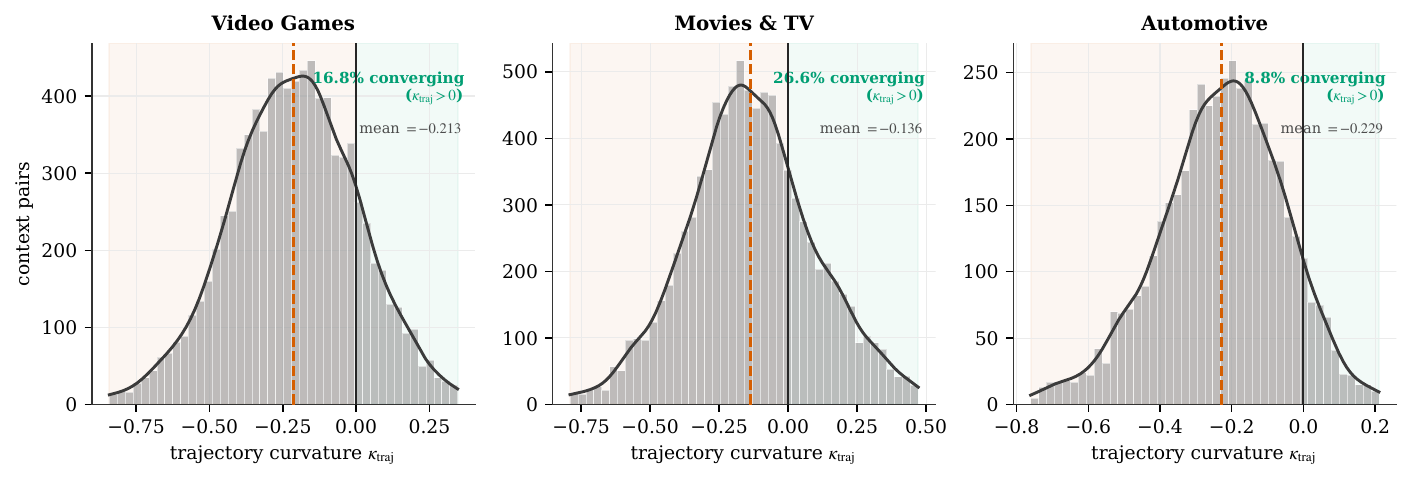}
\caption{Distribution of trajectory-level curvature $\kappa_{\text{traj}}$ across context pairs in each domain.}
\label{fig:traj_hist}
\end{figure}

Trajectory-level curvature is negative on average in all three domains (Fig.~\ref{fig:traj_hist}, Table~\ref{tab:traj}). Only $16.8\%$ of context pairs in Video Games, $26.6\%$ in Movies \& TV, and $8.8\%$ in Automotive have positive curvature. Under this measure, nearby starting contexts therefore tend to produce future-state distributions that are more widely separated than the contexts themselves.

We also examine whether this behaviour is associated with the static curvature of recent-history items. In Video Games and Movies \& TV, contexts with higher static curvature have less negative trajectory-level curvature on average, indicating weaker expansion. This relationship does not hold in Automotive (Table~\ref{tab:traj}, right columns). The association between static geometry and rollout dynamics therefore varies across domains. Further analysis is provided in Appendix~\ref{app:static-grading}.

\section{Discussion and Limitations}

Our results describe how compounding error develops within a sequential recommender's hidden representations. After a counterfactual substitution, autoregressive continuations follow more direct paths and remain farther from clean reference states. Their higher detour ratios are consistent with transitions that cut across the structure formed by these reference states (Section~\ref{sec:phenomenon}). At the distribution level, negative average trajectory curvature indicates that nearby contexts tend to produce more widely separated futures (Section~\ref{sec:traj}). These observations provide complementary views of the geometric changes associated with error propagation.

The results do not establish a causal explanation for the decline in recommendation quality. Naturalness and detour ratio measure properties associated with erroneous rollouts, but the experiments do not isolate whether these properties cause retrieval failures. Similarly, the relationship between static item curvature and trajectory curvature is supported in two domains and does not generalise consistently across all three.

The current measurements also have limits as predictors and intervention targets. Curvature at the perturbation point does not predict the severity of error propagation for an individual trajectory. Moreover, encouraging rollouts to move towards higher curvature at each step did not reliably improve retrieval. An association with more stable dynamics therefore does not, by itself, establish an effective correction strategy.

A further limitation arises in the hyperbolic setting. The tangent-space approximation used in our implementation can produce poorly scaled context distances, making the denominator of $\kappa_{\text{traj}}$ very small and leading to extreme negative values (Appendix~\ref{app:hyperbolic}). These values cannot be interpreted reliably as evidence of stronger dynamical instability. Extending the analysis to hyperbolic representations requires a formulation that accounts for their geometry more directly.

These limitations suggest several directions for further work. One is to test whether training objectives that penalise negative trajectory curvature or high detour ratios improve rollout stability and retrieval performance. Another is to evaluate whether the diagnostics can identify unreliable continuations early enough to trigger a conservative fallback. Applying the same analysis to other recommendation models, failure modes, and settings that account for user responses would help establish how broadly the findings hold.

Our contribution builds on existing counterfactual methods, Ollivier--Ricci curvature, and the distinction between manifold-following and direct Euclidean paths~\citep{wurgaft2026manifold}. We use these tools to characterise the shape of hidden-state drift, extend curvature to distributions of counterfactual futures, and examine how this dynamical measure relates to static item geometry. The resulting analysis provides a basis for studying compounding error through the evolution of internal representations.

\newpage
\bibliography{pmlr-sample}

\newpage

\appendix

\section{Retrieval Behaviour Under Counterfactual Perturbation}
\label{app:retrieval}

Behavioural retrieval mirrors the divergence pattern reported in the main text (Fig.~1). On Video Games with plausible substitutions ($n{=}1660$), mean hit rate at positions 2--5 is $0.119$ under CLEAN, $0.107$ under teacher-forced (A), and $0.058$ under autoregressive (B); the CLEAN-versus-B Wilcoxon signed-rank test gives $p = 2.1\times 10^{-42}$. Under random substitutions ($n{=}1684$), hit rate under B falls further, to $0.037$ ($p = 1.2\times 10^{-73}$). The same directional pattern — CLEAN $>$ A $>$ B, with A close to CLEAN — holds in Movies \& TV and Automotive, consistent with the effect ordering already established via bending energy and tortuosity in Table~\ref{tab:shape} of the main text.

\begin{figure}[h]
\centering
\includegraphics[width=0.95\linewidth]{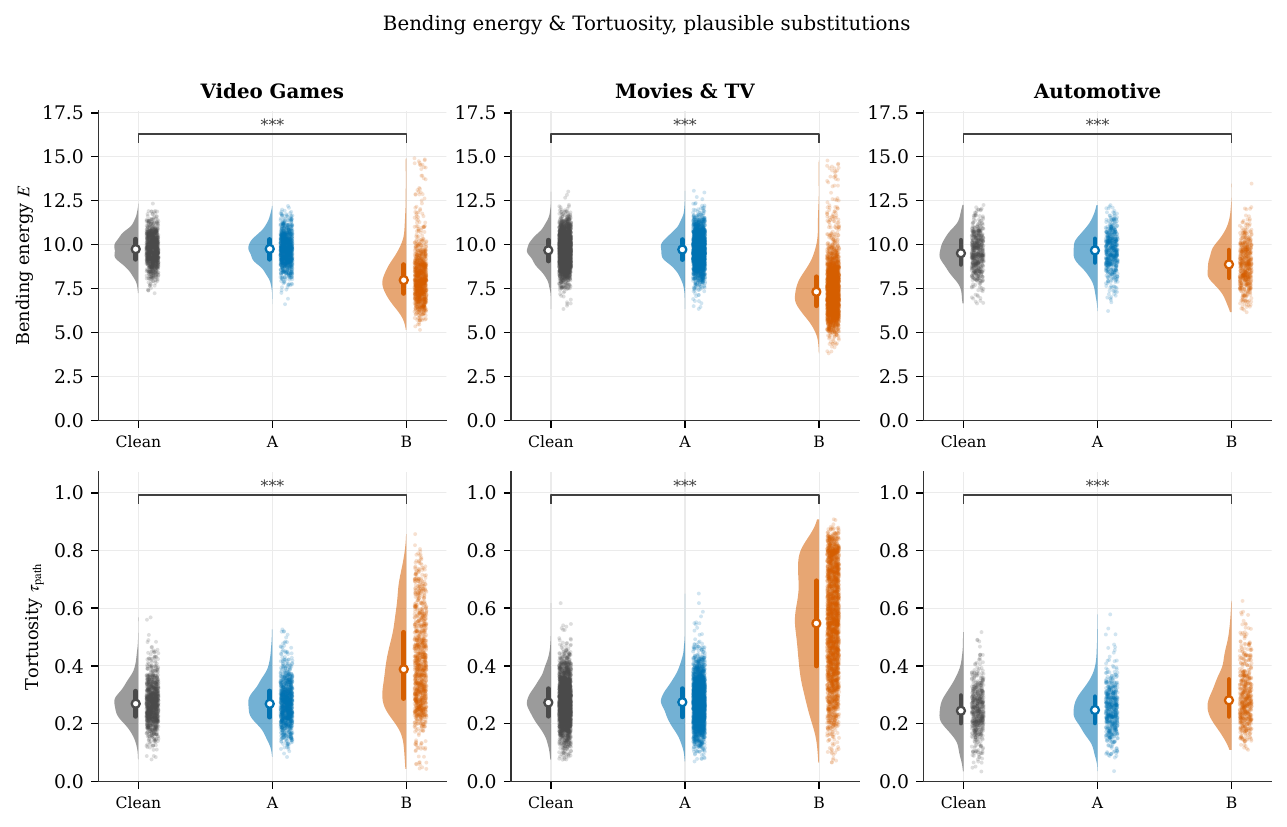}
\caption{Full distributions (not just means) of bending energy and tortuosity across CLEAN, teacher-forced (A), and autoregressive (B), all three domains, plausible substitutions. Automotive's smaller mean gap (Table~\ref{tab:shape}, main text) corresponds to visibly greater distributional overlap between CLEAN and B here.}
\label{fig:shape-violin}
\end{figure}

\section{Static Curvature Predicts Retrieval Failure}
\label{app:static-corr}

\begin{table}[h]
\centering\small
\caption{Partial Spearman correlation between per-item static curvature $\kappa$ (Eq.~\ref{eq:orc}, main text) and leave-one-out retrieval failure, controlling for item popularity. A positive $\rho$ means better-connected items fail less often. BPR-MF embeddings, $k{=}8$.}
\label{tab:static-corr-full}
\begin{tabular}{lccc}
\toprule
Domain & $n_{\text{items}}$ & partial $\rho$ & $p$ \\
\midrule
Video Games  & 1450 & $+0.088$ & $8.5\times 10^{-4}$ \\
Gift Cards   & 113  & $+0.269$ & $4.0\times 10^{-3}$ \\
Automotive   & 1524 & $+0.133$ & $1.8\times 10^{-7}$ \\
Movies \& TV & 1618 & $+0.078$ & $1.7\times 10^{-3}$ \\
\bottomrule
\end{tabular}
\end{table}

Well-connected items are retrieved more reliably in every domain, independent of popularity. The relationship replicates in direction under LightGCN embeddings and at $k{=}16$, and survives a segmented-regression check for threshold (``hockey-stick'') structure in the curvature--failure relationship.

\paragraph{Temporal recency.} On the two domains with sufficient per-user history (Video Games, Movies \& TV), a user's \emph{most recent} curvature exposure predicts near-future retrieval better than their lifetime-average exposure. Tested against 500 randomised temporal orderings of each user's history, the recency effect is significant in both domains ($p = 0.002$), ruling out an aggregate-exposure artefact: temporal position of curvature exposure, not just its average level, carries information.

\begin{figure}[h]
\centering
\includegraphics[width=0.95\linewidth]{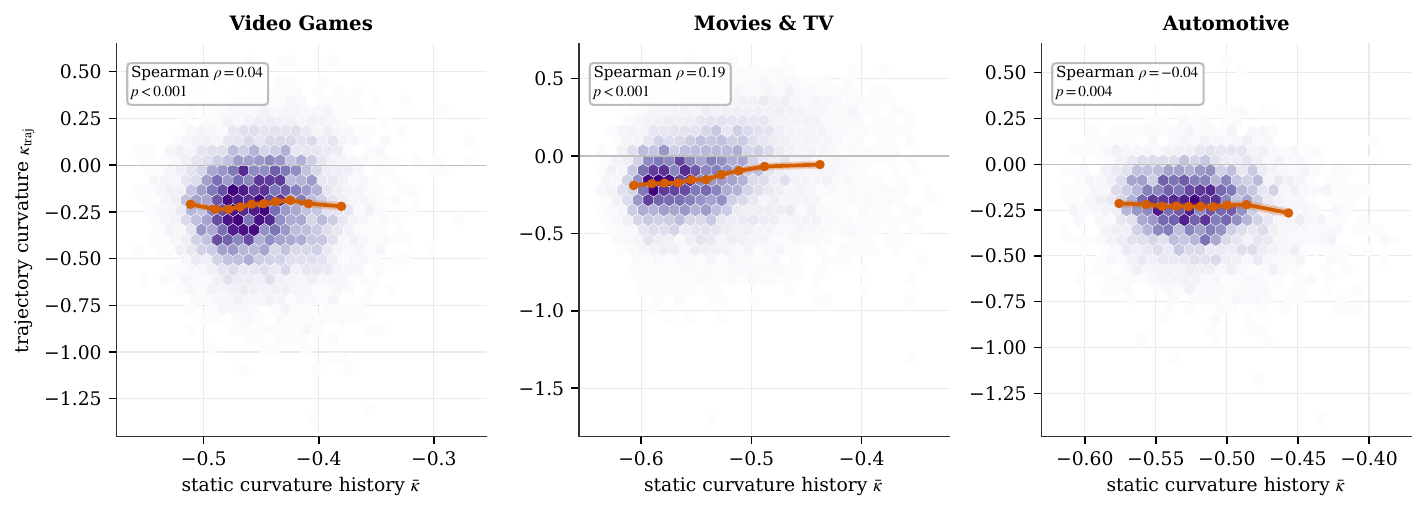}
\caption{Static curvature of recent history $\bar\kappa$ against dynamical curvature $\kappa_{\text{traj}}$, per domain (underlies the grading result in Table~\ref{tab:traj}, main text). Orange: binned mean. Dashed: linear trend. The relationship is clearest in Movies \& TV and weakest in Automotive, matching Table~\ref{tab:traj}.}
\label{fig:curvature-scatter}
\end{figure}

\section{Hyperbolic Embeddings}
\label{app:hyperbolic}

\begin{table}[h]
\centering\small
\caption{Partial Spearman correlation between static curvature and retrieval failure, Poincar\'e ball embeddings. Sign is reversed relative to the Euclidean case (Table~\ref{tab:static-corr-full}): here, better-connected items fail \emph{more} often.}
\label{tab:hyperbolic-corr}
\begin{tabular}{lccc}
\toprule
Domain & $n_{\text{items}}$ & partial $\rho$ & $p$ \\
\midrule
Video Games  & 1450 & $-0.31$ & $2\times 10^{-34}$ \\
Automotive   & 1524 & $-0.19$ & $2\times 10^{-13}$ \\
Movies \& TV & 1618 & $-0.20$ & $1\times 10^{-16}$ \\
\bottomrule
\end{tabular}
\end{table}

In hyperbolic embeddings, the static curvature--failure relationship does not vanish under an ``hyperbolic-fixes-hierarchy'' argument~\citep{nickel2017poincare,10.1145/3442381.3450101,kochurov2020geoopt}; it inverts, strongly and reproducibly (Table~\ref{tab:hyperbolic-corr}). The inversion concentrates in hub regions near the Poincar\'e ball's centre and fades toward the boundary; several confounds (hub popularity, embedding-size choice, curvature-computation method) have been ruled out without identifying a mechanism.

\begin{figure}[h]
\centering
\includegraphics[width=0.95\linewidth]{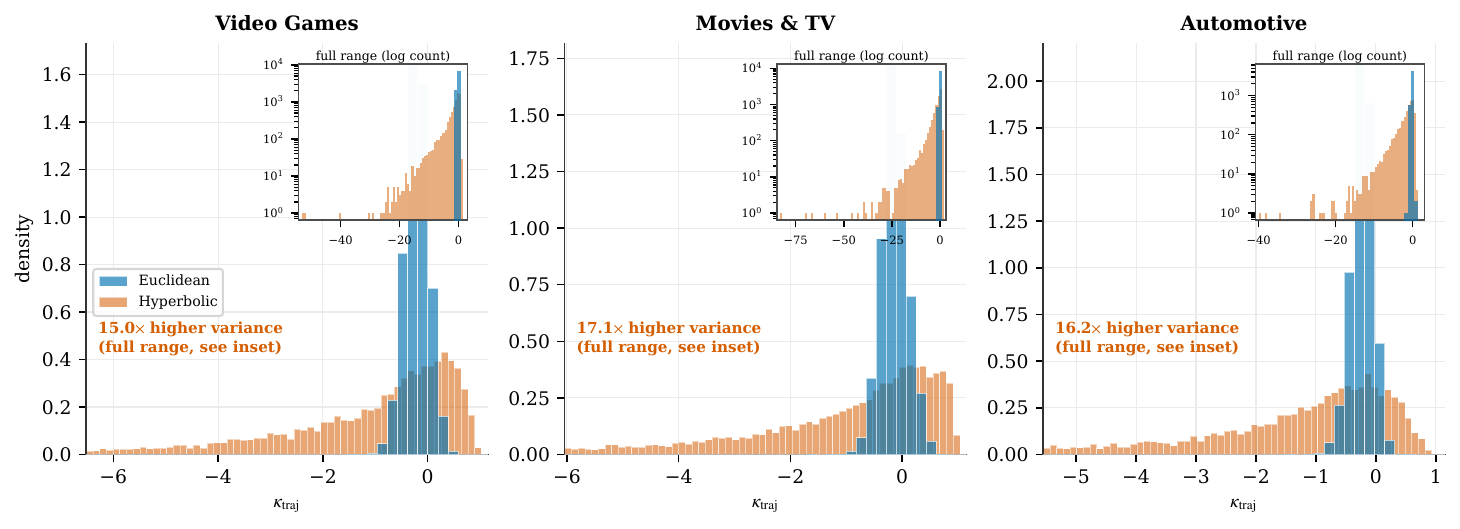}
\caption{Distribution of $\kappa_{\text{traj}}$ under Euclidean and hyperbolic constructions, per domain. The hyperbolic tail is far heavier in every domain, consistently.}
\label{fig:eu-vs-hyp}
\end{figure}

Applying the trajectory-level construction (Eq.~\ref{eq:traj-curv}, main text) in hyperbolic space does not give a trustworthy answer. Figure~\ref{fig:eu-vs-hyp} shows the resulting $\kappa_{\text{traj}}$ distribution is far more dispersed than the Euclidean case in every domain (standard-deviation ratio $14.2\times$, $15.3\times$, $14.8\times$ for Video Games, Movies \& TV, and Automotive respectively), with extreme values reaching below $-25$.

\begin{figure}[h]
\centering
\includegraphics[width=0.95\linewidth]{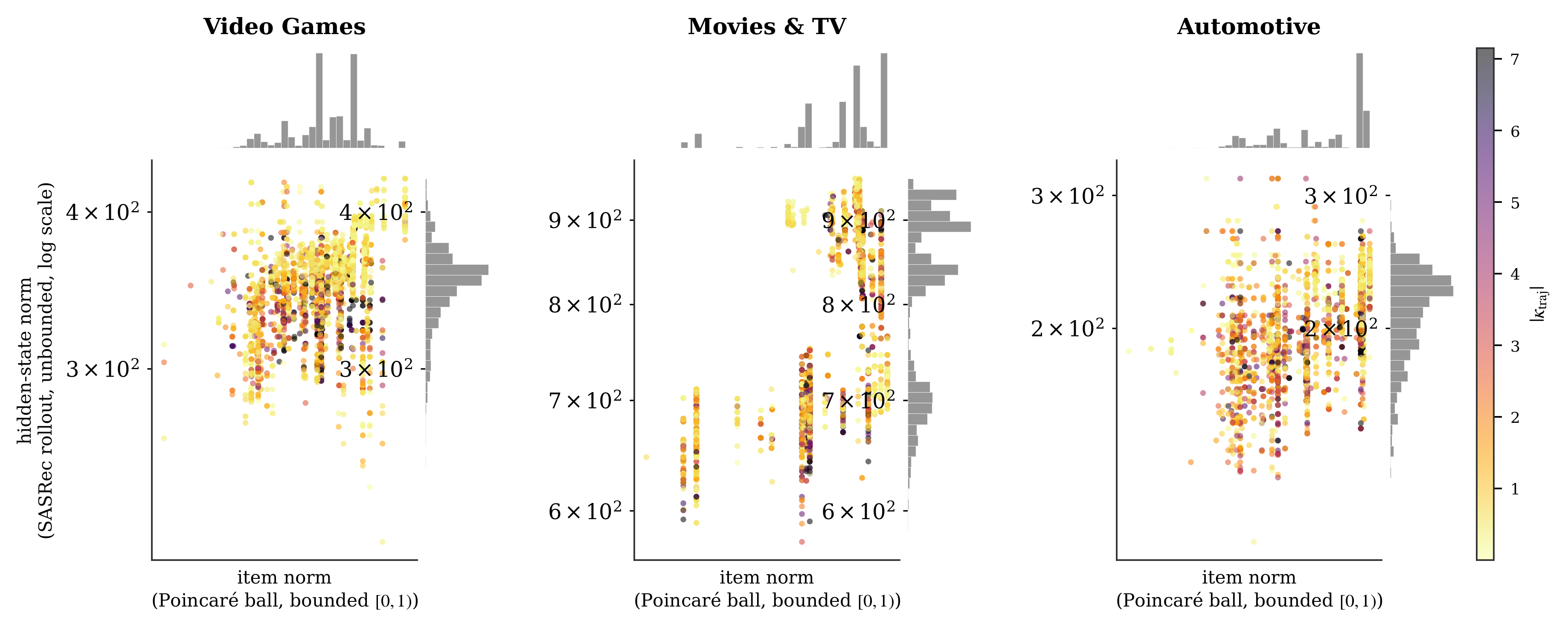}
\caption{Item-embedding norm on the Poincar\'e ball (bounded, x-axis) against SASRec hidden-state norm during rollout (unbounded, y-axis), coloured by $|\kappa_{\text{traj}}|$. The mismatch in scale is the mechanism behind the instability in Fig.~\ref{fig:eu-vs-hyp}.}
\label{fig:breakdown}
\end{figure}

The mechanism is a small-denominator effect, not primarily a boundary-proximity effect. \(\kappa_{\text{traj}} = 1 - W_1/d_{\text{context}}\) is a rational function of $d_{\text{context}}$ and blows up as $d_{\text{context}} \to 0$ with $W_1$ bounded away from zero. Figure~\ref{fig:breakdown} plots, for each context pair, the bounded item-embedding norm on the Poincar\'e ball (which stays in $[0,1)$ as required) against the corresponding SASRec hidden-state norm reached during rollout, which is unbounded and reaches into the hundreds. Item norms concentrate near the boundary as the typical case under our training setup, not as a rare outlier — consistent with the inversion result above — but this alone does not discriminate extreme $\kappa_{\text{traj}}$ values from typical ones; what does is the poorly-scaled $d_{\text{context}}$ produced once hidden-state magnitude departs from the bounded regime the tangent-space approximation assumes. A geodesic-native version of Eq.~\ref{eq:traj-curv} (main text) is needed before the hub-inversion finding of Table~\ref{tab:hyperbolic-corr} can be connected to dynamics honestly.

\section{Related work}
\label{app:related}

\paragraph{Compounding error and exposure bias.} The behavioural analysis of compounding error has a long history in imitation learning. Ross and Bagnell~\citep{pmlr-v9-ross10a} and Ross et al.~\citep{pmlr-v15-ross11a} show that a policy trained only on expert trajectories accumulates error at deployment because it is queried on states its training distribution never covered; Foster et al.~\citep{foster2024behavior} sharpen this analysis for the horizon-dependence of behaviour cloning. The same structural problem was identified early in autoregressive sequence generation~\citep{DBLP:journals/corr/RanzatoCAZ15,bengio2015scheduled} and has recently been reframed for large language models. In recommendation specifically, the problem is usually named exposure bias and posed as a mismatch between the distribution of items a system logs and the distribution it is evaluated against; Gupta et al.~\citep{pmlr-v139-gupta21c} show this mismatch compounds across successive rounds of deployment rather than staying fixed. The standard mitigation is counterfactual data augmentation at training time~\citep{10.1145/3404835.3462855,zhang2021causerec}: synthesise plausible alternative user histories and train on the augmented distribution. All of this work is behavioural. It characterises \emph{that} errors compound and by how much, measured in outcome metrics, but not what compounding looks like as a trajectory inside the model that is doing the compounding. That is the gap this paper addresses.

\paragraph{Geometry in recommender systems.} A separate line of work brings geometry into recommendation, but as a static property of the item embedding space rather than of model dynamics. Hyperbolic and mixed-curvature embeddings are motivated by the observation that item catalogs are often hierarchical or tree-like, and Euclidean space distorts tree metrics~\citep{nickel2017poincare,ganea2018hyperbolic,10.1145/3442381.3450101,10.1007/978-3-642-25878-7_34}. More recently, discrete Ollivier--Ricci curvature, computed once on the item $k$-nearest-neighbour graph, has been used as an architectural signal: to adapt GNN propagation depth per node or to gate between geometric branches of a model. This use of curvature follows graph-learning work connecting negative curvature to information bottlenecks and over-squashing in message passing~\citep{topping2021understanding}. In every case above, curvature is computed once on a fixed graph and then held constant; it is a property of the catalog, not of the trained model's behaviour once rolled forward. We reuse the same mathematical object, Ollivier--Ricci curvature, but apply its defining construction a second time, to the model's own rollout process, which to our knowledge has not been done in this literature.

\paragraph{Geometry of neural representations.} A third line of work, largely outside recommendation, studies the geometry of learned representations directly. Discrete curvature has been used to recover manifold structure from trained embeddings post hoc~\citep{saidi2024recovering}, and sequence models have been shown to encode task-relevant world structure in their internal activations rather than only in their outputs. Closest to our mechanism explanation in Section~\ref{sec:phenomenon}, Wurgaft et al.~\citep{wurgaft2026manifold} fit an activation manifold to a network's natural hidden states and show, via steering interventions, that paths respecting this manifold produce natural model behaviour while straight Euclidean paths cut across it and produce unnatural, off-manifold outputs; they term the latter linear steering. Our naturalness and detour-ratio diagnostics (Section~\ref{sec:phenomenon}) are a direct, non-interventional application of this same distinction: rather than steering the model ourselves, we ask whether the model's own compounding error already behaves like linear steering, as a byproduct of an ordinary counterfactual perturbation.

\paragraph{Optimal transport and Ricci curvature.} Ollivier--Ricci curvature~\citep{ollivier2009ricci,article} is one of several discretisations of Ricci curvature to metric-measure spaces, defined by comparing the Wasserstein-1 transport cost between two points' neighbourhood measures to the graph distance between the points; we solve the underlying transport problems with entropic-regularised Sinkhorn iterations~\citep{cuturi2013sinkhorn} where the point sets are large, and exactly via the Hungarian algorithm where they are small. The construction is agnostic to what a ``neighbourhood'' is, which is what permits Section~\ref{sec:traj}'s extension from static item neighbourhoods to distributions of counterfactual futures reachable from a rollout context; we are not aware of prior work applying Ollivier--Ricci curvature to a trained model's own autoregressive dynamics in this way.

\section{Static Curvature Grades Dynamical Instability}
\label{app:static-grading}

If the same geometric object governs both, the static curvature of a user's recent history should predict the dynamical curvature of rollouts starting from it. Splitting context-pairs at the median static curvature $\bar\kappa$ of recent-history items (Eq.~\ref{eq:orc}, main text), a positive gap between low-$\bar\kappa$ and high-$\bar\kappa$ groups means higher static curvature associates with more stable dynamics (Table~\ref{tab:traj}). Video Games and Movies \& TV show this; Automotive does not.

\begin{table}[h]
\centering\small
\caption{Left: $\kappa_{\text{traj}}$~\eqref{eq:traj-curv} summary per domain (Section~\ref{sec:traj}, main text). Right: mean $\kappa_{\text{traj}}$ split at median static $\bar\kappa$ of recent history; positive gap = higher static curvature, more stable dynamics.}
\label{tab:traj}
\begin{tabular}{lccccccc}
\toprule
Domain &  mean & std & frac.$>0$ & low-$\bar\kappa$ & high-$\bar\kappa$ & gap \\
\midrule
Video Games   & $-0.213$ & $0.225$ & $16.8\%$ & $-0.222$ & $-0.203$ & $+0.019$ \\
Movies \& TV  & $-0.136$ & $0.239$ & $26.6\%$ & $-0.174$ & $-0.098$ & $+0.076$ \\
Automotive    & $-0.229$ & $0.181$ & $8.8\%$  & $-0.225$ & $-0.234$ & $-0.009$ \\
\bottomrule
\end{tabular}
\end{table}

The same static $\kappa$ predicts leave-one-out retrieval failure across all domains, controlling for popularity (Appendix~\ref{app:static-corr}). Two independently constructed geometric objects, one static, one from real rollouts, agree that the same neighbourhoods host the same fragility.

\end{document}